\documentclass[10pt]{article} % For LaTeX2e
\usepackage[preprint]{tmlr}

\usepackage{amsmath,amsfonts,bm}

\def\eqref#1{equation~\ref{#1}}
\def\1{\bm{1}}

\DeclareMathAlphabet{\mathsfit}{\encodingdefault}{\sfdefault}{m}{sl}
\SetMathAlphabet{\mathsfit}{bold}{\encodingdefault}{\sfdefault}{bx}{n}

\newcommand{\R}{\mathbb{R}}

\DeclareMathOperator*{\argmin}{arg\,min}

\usepackage{hyperref}
\usepackage{url}
\usepackage{amssymb,amsthm}
\usepackage{booktabs}
\usepackage{multirow}
\usepackage{graphicx}
\usepackage{xcolor}
\usepackage{algorithm}
\usepackage{algpseudocode}
\usepackage{enumitem}
\usepackage[capitalize,noabbrev]{cleveref}

\usepackage{kotex}

\providecommand{\R}{\mathbb{R}}
\newcommand{\rope}{\mathrm{RoPE}}
\newcommand{\clip}{\mathrm{clip}}
\newcommand{\cC}{\mathcal{C}}
\newcommand{\cE}{\mathcal{E}}
\newcommand{\cG}{\mathcal{G}}
\newcommand{\ours}{SW-LM}

\newtheorem{theorem}{Theorem}[section]
\newtheorem{proposition}[theorem]{Proposition}
\newtheorem{lemma}[theorem]{Lemma}

\theoremstyle{definition}
\newtheorem{remark}[theorem]{Remark}

\title{Scale-Weighted Lloyd--Max Activation Codebooks\\for Low-Bit LLM Quantization}

\author{\name Seokhun Park \email shrdid@snu.ac.kr \\
        \addr Department of Statistics\\
        Seoul National University\\
        Seoul, Republic of Korea}

\def\month{MM}  % Insert correct month for camera-ready version
\def\year{YYYY} % Insert correct year for camera-ready version
\def\openreview{\url{https://openreview.net/forum?id=XXXX}} % Insert correct link to OpenReview for camera-ready version

\begin{document}

\maketitle

\begin{abstract}
Rotation-based methods such as QuaRot make 4-bit activation quantization of large language models (LLMs) possible by spreading the outliers over all channels.
These methods still quantize the rotated activations onto a uniform grid, which is not the best choice for accuracy.
A non-uniform codebook learned by the Lloyd--Max algorithm can reduce the quantization error, but we find that the standard, unweighted codebook can be worse than the uniform grid.
We show that, under per-token quantization, the reconstruction error of the activations equals the Lloyd--Max objective in which each normalized value is weighted by the squared scale of its token, which the unweighted codebook ignores.
Based on this, we propose the scale-weighted Lloyd--Max codebook (\ours{}).
We theoretically prove that its iterations, starting from the uniform grid, never increase the reconstruction error.
We also propose \ours{}-INT8, whose levels lie on the 8-bit integer grid so that current hardware can use INT8 arithmetic, and find its best codebook exactly by dynamic programming.
On four LLMs, \ours{} lowers the perplexity of QuaRot in every setting and keeps or improves its average zero-shot accuracy over eight tasks, with the largest gains at 3-bit activations.
\end{abstract}

% ===========================================================================
\section{Introduction}
\label{sec:intro}
% ===========================================================================

Large language models (LLMs) keep growing in size, and the memory and computation needed for their inference have become a major obstacle to deployment.
Post-training quantization (PTQ) is one of the most popular ways to reduce this cost \citep{dettmers2022gpt3,xiao2023smoothquant,frantar2022gptq}.
It represents the weights and activations of a pretrained model with a small number of bits, without retraining.

LLM inference has two stages.
The first is the prefill stage, in which the model reads the input prompt.
All tokens of the prompt are processed at once, the keys and values of these tokens at every layer are stored in the KV cache, and the first output token is generated.
The second is the decoding stage, in which the remaining output tokens are generated one at a time.
Each step uses the KV cache of all previous tokens and adds the keys and values of the new token to it.

The two stages have different bottlenecks.
In the prefill stage, the weights read from memory are reused across many tokens, so most of the time is spent on computation.
In the decoding stage, the weights and the KV cache must be read again for every new token, so most of the time is spent on memory access.
Quantizing only the weights (e.g., W4A16) reduces the data read at each step and thus speeds up decoding.
Quantizing the activations as well (e.g., W4A4) allows the matrix multiplications to run with low-bit integer arithmetic \citep{jacob2018quantization}, which also speeds up the prefill stage.

Quantizing activations to 4 bits, however, is much harder than quantizing weights, mainly because of outliers.
In LLMs, a few channels and a few tokens of the activations have much larger magnitudes than the rest \citep{dettmers2022gpt3,sun2024massive}.
These few large values widen the quantization range, so most of the other values fall into only a few levels of the uniform grid and lose precision.
Unlike the weights, the activations change with every input, so their outliers cannot be handled once before deployment.
Rotation-based methods address this problem by multiplying the weights and activations by orthogonal matrices before quantization \citep{chee2023quip,tseng2024quipsharp,ashkboos2024quarot,liu2025spinquant}.
Since the weights are rotated in the opposite direction, the output of each layer does not change before quantization.
In particular, QuaRot \citep{ashkboos2024quarot} uses Hadamard rotations, which spread the outliers over all channels and can be applied quickly at inference time.
With these rotations, QuaRot achieves W4A4KV4 inference with a small loss of accuracy.
% However, a rotation preserves the norm of each token, so tokens with massive activations still have much larger scales than the others after rotation.

Rotation changes the input of the activation quantizer, but not the quantizer itself.
QuaRot still maps each rotated activation onto a uniform grid by dynamic per-token asymmetric quantization.
The uniform grid suits values that are spread evenly, but the normalized activations are concentrated in the middle of the range.
A natural remedy is to replace the uniform grid by a non-uniform codebook learned from calibration data.
Non-uniform codebooks have been used successfully for the weights \citep{kim2023squeezellm,dettmers2023qlora,elhoushi2025any4}, for the KV cache \citep{hooper2024kvquant}, and for block-scaled quantization of LLMs \citep{elangovan2025bcq}.
However, when we apply the standard, unweighted Lloyd--Max codebook to the per-token activations of an LLM, it can be \emph{worse} than the uniform grid (see Section \ref{sec:exp_weighting}).

In this paper, we show that this failure comes from a mismatch between what the Lloyd--Max algorithm minimizes and the error that actually matters.
Under per-token quantization, the values of each token are divided by the scale $s_t$ of that token before quantization.
Hence, the same error in $[0,1]$ becomes a much larger error in the original values for a token with a larger scale.
More precisely, the reconstruction error equals the error in $[0,1]$ multiplied by $s_t^2$ (see \cref{prop:decomp}).
The unweighted Lloyd--Max algorithm ignores this and treats all tokens equally.
Its levels therefore fit the many small-scale tokens, while the few large-scale tokens are poorly quantized.
In some layers, these few tokens cause most of the reconstruction error, and the unweighted codebook becomes much worse than the uniform grid (see Figure \ref{fig:analysis}c).
To fix this mismatch, we weight each value by the squared scale of its token, and call the resulting codebook the \emph{scale-weighted Lloyd--Max codebook} (\ours{}).
\ours{} needs only forward passes for calibration and keeps the per-token scales and zero points of the uniform quantizer.
It can be used on top of rotation-based methods such as QuaRot \citep{ashkboos2024quarot} and SpinQuant \citep{liu2025spinquant}. 

To sum up, our key contributions are summarized as follows.

\begin{itemize}
\item We show that, under per-token quantization, the activation reconstruction error is exactly the Lloyd--Max objective in which each normalized value is weighted by the squared scale of its token.

\item We propose the scale-weighted Lloyd--Max codebook (\ours{}), which learns one activation codebook per linear layer with this weight. We theoretically show that its Lloyd iterations, starting from the uniform grid, never increase the reconstruction error.

\item We propose \ours{}-INT8, a variant whose levels lie on the 8-bit integer grid, so that the matrix products can use the INT8 arithmetic of current hardware. We show that its best codebook can be found exactly by dynamic programming.

\item We demonstrate on four LLMs that \ours{} consistently improves the perplexity of QuaRot and keeps or improves its zero-shot accuracy, with the largest gains at 3-bit activations. 
We also show that \ours{} greatly reduces the error in layers where a few tokens with massive activations dominate, while the unweighted codebook increases it.
\end{itemize}

% ===========================================================================
\section{Background}
\label{sec:background}
Post-training quantization of LLMs is applied to two kinds of values: the weights and the activations.
Consider a linear layer $y=Wx$ with $W\in\R^{d'\times d}$, and let $x_t=(x_{t1},\dots,x_{td})^\top\in\R^d$ be the input activation of the $t$-th token.
The weights $W$ are fixed after training, so they can be quantized once before deployment.
Since this is done offline, weight quantization can use slower but more accurate methods.
In contrast, the activations $x_t$ change with every input, so they must be quantized during inference, and the quantization itself must be fast.
The KV cache, which stores the keys and values of previous tokens, is a special case of the activations and is often quantized as well \citep{hooper2024kvquant,ashkboos2024quarot}.
In this section, we describe weight quantization (\cref{sec:weightquant}), activation quantization (\cref{sec:actquant}), rotation, which is applied to both (\cref{sec:quarot}), and how the codebook of the activation quantizer can be chosen (\cref{sec:lloyd}).

\subsection{Weight quantization}
\label{sec:weightquant}
GPTQ \citep{frantar2022gptq} is the most widely used method for weight quantization.
Let $X\in\R^{d\times n}$ be the matrix whose columns are the inputs $x_t$ of the layer on $n$ calibration tokens.
GPTQ finds the quantized weight $\hat W$, whose entries lie on the uniform grid, that minimizes the error of the layer output,
\begin{equation}
  \|WX-\hat WX\|_F^2=\sum_{i=1}^{d'}(w_i-\hat w_i)^\top XX^\top(w_i-\hat w_i),
  \label{eq:gptq}
\end{equation}
where $\|\cdot\|_F$ is the Frobenius norm, and $w_i^\top$ and $\hat w_i^\top$ are the $i$-th rows of $W$ and $\hat W$.
GPTQ keeps a uniform grid and quantizes the weights one column at a time, adjusting the remaining weights to compensate for the error.
Since the activations change with every input, such compensation cannot be applied to them at inference time.
% Our method therefore changes the codebook of the activation quantizer instead, and we use it together with GPTQ for the weights.

\subsection{Activation quantization}
\label{sec:actquant}
\label{sec:pertoken}
For $b$-bit quantization, let $L=2^b$ be the number of levels and $\cC=\{c_1<\dots<c_L\}$ a set of levels, which we call a \emph{codebook}.
For a real value $u\in\R$, we denote by $Q_{\cC}(u)=\argmin_{c\in\cC}|u-c|$ the level in $\cC$ closest to $u$, and $u$ is quantized to $Q_{\cC}(u)$.
We first review the most common activation quantizer in post-training quantization, \emph{dynamic per-token asymmetric quantization}, which is also used by QuaRot and on which our method is built.
It computes a scale $s_t$ and a zero point $z_t$ for each token at inference time:
\begin{equation}
  s_t = r\,\bigl(\max_j x_{tj} - \min_j x_{tj}\bigr), \qquad
  z_t = r \min_j x_{tj},
  \label{eq:scale}
\end{equation}
where $r\in(0,1]$ is a fixed clipping ratio.
The values of the token are then mapped to $[0,1]$ by
\begin{equation}
  \tilde u_{tj} = \frac{x_{tj}-z_t}{s_t}, \qquad u_{tj}=\clip(\tilde u_{tj},0,1),
  \label{eq:normalize}
\end{equation}
where $\clip(u,0,1)=\min\{\max\{u,0\},1\}$ sets values below $0$ to $0$ and values above $1$ to $1$.
When $r<1$, the range of the token is shrunk to $[r\min_j x_{tj},\, r\max_j x_{tj}]$, and the values outside this range are clipped.
Each $u_{tj}$ is quantized to its nearest level $Q_{\cC}(u_{tj})$, and the original value is reconstructed as
\begin{equation}
  \hat x_{tj} = s_t\, Q_{\cC}(u_{tj}) + z_t .
  \label{eq:recon}
\end{equation}
Only the index of the level of each entry ($b$ bits) and the pair $(s_t,z_t)$ of each token are stored.

The quantizer above is determined by the choice of the codebook $\cC$.
Most existing methods, including round-to-nearest (RTN), SmoothQuant \citep{xiao2023smoothquant} and QuaRot \citep{ashkboos2024quarot}, use the uniform grid $c_k=(k-1)/(L-1)$.
In this case, each level is proportional to its integer index $q_{tj}\in\{0,\dots,L-1\}$, so that $\hat x_{tj}=s_t q_{tj}/(L-1)+z_t$.
Hence, in a matrix product, the indices can be multiplied by fast integer arithmetic and the scales applied afterwards \citep{jacob2018quantization}.
However, the uniform grid places the levels evenly over $[0,1]$, regardless of where the values actually lie.
When most values are concentrated in a small part of $[0,1]$, only a few levels are used often, and the quantization error is larger than necessary (\cref{sec:lloyd}).
Our method keeps this quantizer unchanged except for the codebook $\cC$.

\subsection{Rotation}
\label{sec:quarot}
Rotation-based methods are applied before the weight and activation quantizers above.
They multiply the activations by an orthogonal matrix $H$ before quantization, so that the outliers are spread over all channels.
Since $Wx=(WH^\top)(Hx)$, the weights are rotated accordingly.
The rotated weight $W'=WH^\top$ is computed once and quantized by GPTQ, and the rotated activation $x'=Hx$ is quantized at inference time by the quantizer of \cref{sec:actquant}.
Before quantization, the rotation does not change the output of the layer \citep{ashkboos2024quarot,liu2025spinquant}.
A good rotation should spread the outliers evenly over all channels, and it should be cheap to apply, since $Hx$ is computed for every token at inference time.

Representative rotation-based methods are as follows.
QuIP \citep{chee2023quip} showed that multiplying the weights by random orthogonal matrices spreads their large values evenly, which enables weight quantization down to 2 bits.
QuaRot \citep{ashkboos2024quarot} extended this idea to the activations by using randomized Hadamard matrices.
Since all entries of a Hadamard matrix have the same magnitude, a large value in one channel is split into small pieces across all channels.
However, the accuracy of QuaRot depends on which random rotation is chosen.
SpinQuant \citep{liu2025spinquant} addresses this by learning the rotations from a small amount of data, while keeping the weights fixed.

Note that a rotation preserves the norm of each token.
Hence, it spreads the outliers within a token, but a token with massive activations still has a much larger scale $s_t$ than the others after rotation (see \cref{fig:token_scales}).
Throughout this paper, $x_t$ denotes the rotated activation.

\begin{figure}
    \centering
    \includegraphics[width=0.8\linewidth]{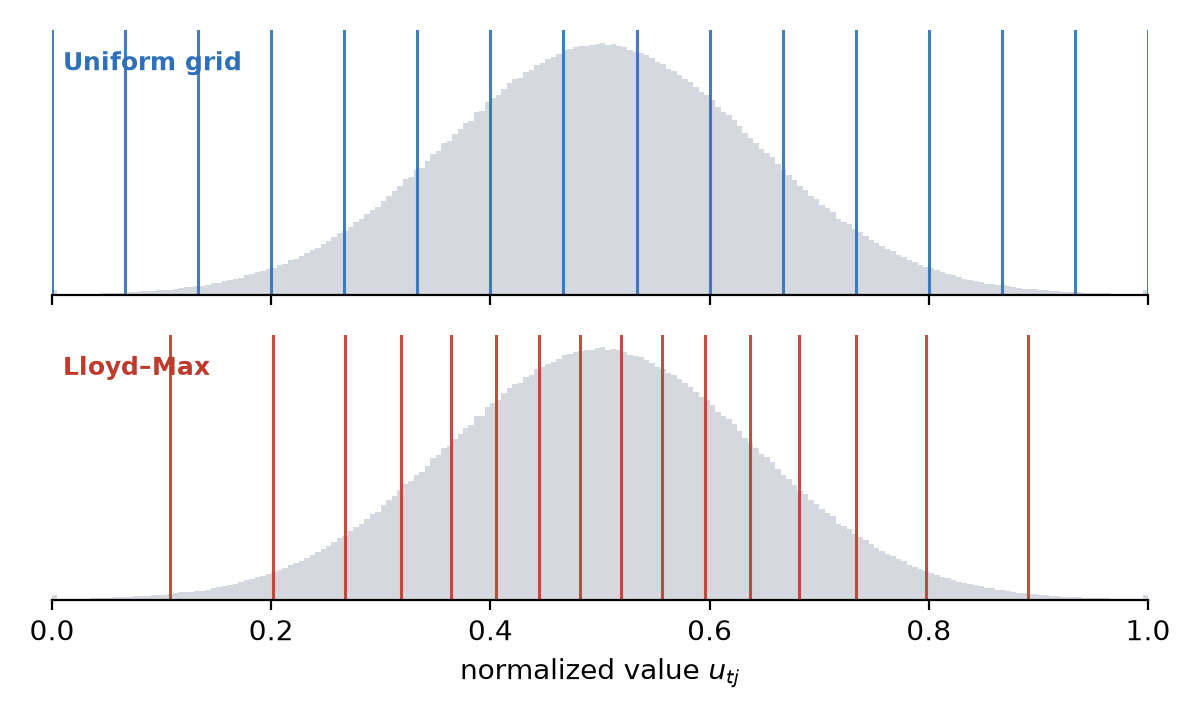}
    \caption{Histogram of the normalized activations $u_{tj}$ after rotation, with the 16 levels of the uniform grid (top) and the Lloyd--Max codebook (bottom).}
    \label{fig:hist}
\end{figure}

\subsection{Choosing the codebook}
\label{sec:lloyd}
After rotation, the values of a token have few outliers and are roughly bell-shaped: most of them are near the middle and only a few are near the two ends (\cref{fig:hist}).
Since the scale $s_t$ is set by the most extreme values of the token, most of the normalized values $u_{tj}$ fall in the middle of $[0,1]$.
The uniform grid, however, places as many levels near the two ends, where values are rare, as in the middle, where most values are.
Hence, even after rotation, the uniform grid is not the best choice, and the levels should be placed according to the distribution of the values.

A natural way to choose a non-uniform codebook from data is the Lloyd--Max quantizer \citep{lloyd1982least,max1960quantizing}.
Given values $u_1,\dots,u_N$, each with a nonnegative importance $\alpha_i$, it seeks a codebook $\cC$ of size $L$ minimizing $\sum_{i}\alpha_i(u_i-Q_{\cC}(u_i))^2$.
The Lloyd algorithm alternates between (i) assigning each $u_i$ to its nearest level and (ii) moving each level to the $\alpha$-weighted mean of the values assigned to it.
It is the weighted $k$-means algorithm in one dimension \citep{gray1998quantization}.
The resulting codebook depends on how the importance $\alpha_i$ is chosen.

Most non-uniform codebooks for LLMs have been developed for the model weights.
SqueezeLLM \citep{kim2023squeezellm} and any4 \citep{elhoushi2025any4} learn weight codebooks by weighted $k$-means, where SqueezeLLM uses the diagonal Fisher information as $\alpha_i$, and KVQuant \citep{hooper2024kvquant} uses the same idea for the KV cache.
Codebooks for activations have received much less attention.
LO-BCQ \citep{elangovan2025bcq} learns several unweighted Lloyd--Max codebooks ($\alpha_i=1$), among which each block of activations selects one.
In contrast, we propose a new choice of the importance for activation codebooks.
We show that it makes the Lloyd--Max objective equal to the actual reconstruction error of the activations, and that it outperforms both the uniform grid and the unweighted codebook in experiments.

Non-uniform codebooks, however, come with a cost in speed.
Fast integer arithmetic is possible only when the levels are evenly spaced, as in the uniform grid \citep{jacob2018quantization}.
When the weight matrix $W$ is quantized with a non-uniform codebook, a small table that stores the actual value of each level is used instead \citep{kim2023squeezellm,guo2024flute,elhoushi2025any4}.
This works well in the decoding stage, where reading the weights from memory takes most of the time.
When the activations are quantized with a non-uniform codebook, however, there is no fast method yet for the prefill stage, where the computation takes most of the time.
This is because current GPUs support fast matrix multiplication only for a few fixed number formats, so learned levels must be converted before each multiplication.
This limitation is shared by all activation codebooks, including LO-BCQ \citep{elangovan2025bcq} and RCP \citep{choi2025rcp}, and would be removed by hardware that supports multiplication with codebook values directly.
FP4 formats such as MXFP4 \citep{rouhani2023microscaling} and NVFP4 have non-uniform levels and are supported by recent GPUs, but their levels are fixed and are not learned from data.

% ===========================================================================
\section{Proposed method}
\label{sec:method}
As described in \cref{sec:lloyd}, a codebook can be learned by the Lloyd--Max algorithm, and the remaining question is how to choose the importance of each value.
In this section, we choose the importance from the error that we actually want to reduce (\cref{sec:decomp}), and based on this, we propose the scale-weighted Lloyd--Max codebook (\ours{}) in \cref{sec:swlm}.

The calibration data is a small set of text sequences.
We pass them through the model and collect the rotated activations $x_t$ of all tokens, where $t$ indexes the tokens.
For a given codebook $\cC$, let $\hat x_t(\cC)$ be the reconstruction of $x_t$ by the quantizer of \cref{sec:actquant}, whose entries are
\begin{equation*}
  \hat x_{tj}(\cC)=s_t\,Q_{\cC}(u_{tj})+z_t, \qquad j=1,\dots,d.
\end{equation*}
What we actually want to reduce is the total squared error of the reconstructed activations,
\begin{equation}
  \cE(\cC)=\sum_t\bigl\|x_t-\hat x_t(\cC)\bigr\|_2^2
  =\sum_t\sum_{j=1}^d\bigl(x_{tj}-s_t\,Q_{\cC}(u_{tj})-z_t\bigr)^2 ,
  \label{eq:recon_error}
\end{equation}
where the sum is over all tokens in the calibration data.
Here, $s_t$, $z_t$ and $u_{tj}$ are determined by the data, and only the levels $Q_{\cC}(u_{tj})$ depend on the codebook.

\subsection{Choosing the importance}
\label{sec:decomp}
We look for an importance under which minimizing the Lloyd--Max objective is the same as minimizing the reconstruction error $\cE$.
For importances $\alpha_{tj}\ge0$, the Lloyd--Max objective on the normalized values is
\begin{equation}
  J_\alpha(\cC)=\sum_t\sum_{j=1}^d \alpha_{tj}\bigl(\tilde u_{tj}-Q_{\cC}(\tilde u_{tj})\bigr)^2 .
  \label{eq:lm_obj}
\end{equation}
We use the squared scale of each token as the importance, $\alpha_{tj}=s_t^2$, and write $J$ for $J_\alpha$ with this choice.
The following proposition shows that, with this importance, the Lloyd--Max objective equals the reconstruction error \eqref{eq:recon_error}.

\begin{proposition}
\label{prop:decomp}
Assume $s_t>0$ for all $t$.
If $\alpha_{tj}=s_t^2$ for all $t$ and $j$, then $J_\alpha(\cC)=\cE(\cC)$ for every codebook $\cC\subseteq[0,1]$.
Consequently, a codebook minimizes $J$ if and only if it minimizes $\cE$.
\end{proposition}

The proof is given in \cref{app:proof_decomp}.
In contrast, the unweighted codebook ($\alpha_{tj}=1$) gives every token the same importance, so it minimizes a different quantity from the reconstruction error.
\subsection{Scale-weighted Lloyd--Max codebook}
\label{sec:swlm}
By \cref{prop:decomp}, minimizing $J$ is the same as minimizing the reconstruction error.
Hence, \ours{} learns the codebook of each linear layer $\ell$ by
\begin{equation}
  \cC^{(\ell)} = \argmin_{\cC\subseteq\mathcal{D},\,|\cC|=L} J(\cC),
  \label{eq:obj}
\end{equation}
where $J$ is computed from the calibration activations of layer $\ell$, $L=2^b$ is the number of levels for $b$-bit quantization, and $\mathcal{D}\subseteq[0,1]$ is the set of values that the levels may take.
We consider two choices of $\mathcal{D}$.

\begin{algorithm}[t]
\small
\caption{\ours{} for one linear layer}
\label{alg:swlm}
\begin{algorithmic}[1]
\Require Calibration activations $\{x_t\}$, bit-width $b$, clipping ratio $r$,
\Statex \hspace{\algorithmicindent} set of allowed level values $\mathcal{D}\in\{[0,1],\,\cG\}$, maximum number of iterations $I$
\State $L\gets 2^b$
\State Compute $s_t$, $z_t$ and $\tilde u_{tj}$ by \eqref{eq:scale}--\eqref{eq:normalize}
\If{$\mathcal{D}=\cG$} \Comment{\ours{}-INT8}
  \State Among the 256 grid points, find the $L$ levels with the smallest $J$ 
  \State \Return these levels
\EndIf
\State Initialize $c_k\gets (k-1)/(L-1)$ for $k=1,\dots,L$ \Comment{\ours{}; uniform grid}
\For{$i=1,\dots,I$}
  \State \textbf{Assign:} $a(t,j)\gets\argmin_{k}|\tilde u_{tj}-c_k|$ for all $(t,j)$
  \State \textbf{Update:} for each $k$ with at least one assigned value,
  \Statex \hspace{\algorithmicindent}\hspace{\algorithmicindent}
         $c_k\gets\clip\!\left(\dfrac{\sum_{(t,j):\,a(t,j)=k} s_t^2\,\tilde u_{tj}}{\sum_{(t,j):\,a(t,j)=k} s_t^2},\,0,\,1\right)$
  \If{no level changed} \textbf{break} \EndIf
\EndFor
\State \Return $\{c_1,\dots,c_L\}$
\end{algorithmic}
\end{algorithm}
\begin{itemize}
  \item \textbf{\ours{}} uses $\mathcal{D}=[0,1]$, so the levels can take any value in $[0,1]$.
  \item \textbf{\ours{}-INT8} uses the 8-bit integer grid $\mathcal{D}=\cG=\{0,\tfrac{1}{255},\tfrac{2}{255},\dots,1\}$, so every level is an integer multiple of $1/255$.
\end{itemize}

For \ours{}, we minimize \eqref{eq:obj} by the weighted Lloyd algorithm (\cref{alg:swlm}).
Starting from the uniform grid, the algorithm repeats two steps: it assigns each normalized value to its nearest level, and then moves each level to the $s_t^2$-weighted mean of the values assigned to it.

Since the levels of \ours{} can take any value in $[0,1]$, they cannot be used with fast integer arithmetic (see \cref{sec:lloyd}).
\ours{}-INT8 partly addresses this.
Since every level is an integer multiple of $1/255$, each $b$-bit index can be converted to an 8-bit integer by a small table.
Hence, the activations are stored with $b$ bits, and the matrix products can use the INT8 arithmetic of current hardware.
Moreover, the best codebook of \ours{}-INT8 among all choices of $L$ grid points can be found exactly by an efficient search (see Appendix \ref{app:dp}).

\begin{proposition}[Properties of \ours{}]
\label{thm:lloyd}
Assume $r=1$, and let $\cC_{\mathrm{unif}}$ be the uniform grid.
All errors are measured on the calibration data.
\begin{enumerate}
    \item[(a)] \textbf{\ours{}.} Let $\cC^{(i)}$ be the codebook after the $i$-th iteration of \cref{alg:swlm}, and $\hat\cC$ the returned codebook. Then $J(\cC^{(i+1)})\le J(\cC^{(i)})$ for every $i$, and if $I$ is large enough, the levels stop changing after finitely many iterations. At that point, every value is assigned to its nearest level, and every level with at least one assigned value is the $s_t^2$-weighted mean of its assigned values. Moreover, $\cE(\hat\cC)\le\cE(\cC_{\mathrm{unif}})$.
  \item[(b)] \textbf{\ours{}-INT8.} The returned codebook minimizes $\cE$ over all codebooks of $L$ levels in $\cG$. If $L-1$ divides $255$ (e.g., $b=2$ or $4$), then $\cE(\cC^{(\ell)}_{\mathrm{INT8}})\le\cE(\cC_{\mathrm{unif}})$.
\end{enumerate}
\end{proposition}

The proof of \cref{thm:lloyd} is given in \cref{app:proof_lloyd}.
Part (a) shows that, on the calibration data, \ours{} is never worse than the uniform grid in reconstruction error, because the algorithm starts from the uniform grid and never increases $J=\cE$.
However, the Lloyd algorithm may stop at a local minimizer rather than the best codebook \citep{gray1998quantization}.
Part (b) shows that \ours{}-INT8 avoids this problem on the 8-bit grid, since it finds the best codebook among all codebooks on the grid.

\begin{remark}[Inference]
\label{rem:inference}
After calibration, the codebook of each layer is fixed.
At inference time, the scale and zero point of each token are computed by \eqref{eq:scale}, as in the uniform quantizer.
Each normalized value is then mapped to the index of its nearest level by comparing it with the midpoints between neighboring levels, which are computed in advance.
The activation is reconstructed by \eqref{eq:recon} with the levels of the layer.
The only additional memory is the $L$ levels of each layer.
\end{remark}

% ===========================================================================
\section{Experiments}
\label{sec:exp}
% ===========================================================================

\subsection{Setup}
\label{sec:setup}

\paragraph{Models.}
We use four LLMs: Qwen3-8B, Qwen3-14B \citep{yang2025qwen3}, Mistral-7B \citep{jiang2023mistral} and Qwen2.5-7B \citep{qwen2025qwen25}.
For all methods, the weights are quantized to 4 bits by GPTQ, and the activations by the per-token quantizer of \cref{sec:actquant}.

\paragraph{Compared methods.}
All methods use the same rotation (QuaRot) and the same weight quantization (GPTQ).
Note that we also apply \ours{} on top of SpinQuant \citep{liu2025spinquant}, which learns the rotations instead of using random ones (see Appendix \ref{app:spinquant}).
All methods use the same per-token quantizer and differ only in its codebook:
\begin{itemize}
  \item \textbf{Uniform}: the uniform grid, which is the original QuaRot \citep{ashkboos2024quarot}.
  \item \textbf{Unweighted}: the codebook learned by the Lloyd--Max algorithm with $\alpha_{tj}=1$.
  \item \textbf{Fisher}: the codebook learned by the Lloyd--Max algorithm with the diagonal Fisher information as the importance, as in SqueezeLLM \citep{kim2023squeezellm}.
  %\item \textbf{LO-BCQ} \citep{elangovan2025bcq}: multiple codebooks learned with $\alpha_{tj}=1$ and block-wise scales, one selected per block.
  \item \textbf{\ours{}} and \textbf{\ours{}-INT8}: our codebooks with $\alpha_{tj}=s_t^2$.
\end{itemize}

\paragraph{Datasets.}
We measure perplexity on WikiText-2 \citep{merity2016pointer} and C4 \citep{raffel2020exploring}.
For zero-shot evaluation, we use eight datasets:
PIQA \citep{bisk2020piqa}, ARC-Easy and ARC-Challenge \citep{clark2018think}, HellaSwag \citep{zellers2019hellaswag},
WinoGrande \citep{sakaguchi2021winogrande}, LAMBADA \citep{paperno2016lambada}, BoolQ \citep{clark2019boolq}, and
OpenBookQA \citep{mihaylov2018can}.
The calibration data for the codebooks and GPTQ are 128 sequences of 2048 tokens drawn at random from the WikiText-2 training split.

\paragraph{Evaluation.}
We evaluate all methods in two ways.
\begin{itemize}[leftmargin=*,nosep]
\item \emph{Perplexity} on the WikiText-2 test split and the C4 validation split, with sequence length 2,048.
It measures how well the model predicts the next token in a text, and is the exponential of the average negative log-likelihood per token. Lower is better.
\item \emph{Zero-shot accuracy}, averaged over the eight tasks, using lm-evaluation-harness \citep{gao2024lmeval}.
Higher is better.
\end{itemize}

Further details of setup are given in Appendix~\ref{app:details}.

\begin{table}[t]
\centering
\caption{Effect of \ours{} on QuaRot. Without \ours{} ($\times$), QuaRot uses the uniform grid; with \ours{} ($\checkmark$), only the activation codebook is replaced. Both use the same rotation and act-order GPTQ. Each entry is the mean ($\pm$ standard deviation) over three seeds. The better mean in each pair is in bold. Zero-shot is the mean accuracy (\%) over eight tasks.}
\label{tab:main}
\small
\begin{tabular}{llcccccc}
\toprule
 & & \multicolumn{2}{c}{WikiText-2 PPL $\downarrow$} & \multicolumn{2}{c}{C4 PPL $\downarrow$} & \multicolumn{2}{c}{Zero-shot $\uparrow$} \\
\cmidrule(lr){3-4}\cmidrule(lr){5-6}\cmidrule(lr){7-8}
Model & Setting & $\times$ & $\checkmark$ & $\times$ & $\checkmark$ & $\times$ & $\checkmark$ \\
\midrule
\multirow{3}{*}{Qwen3-8B}
  & W4A4    & 10.34{\scriptsize$\pm$0.04} & \textbf{10.26}{\scriptsize$\pm$0.02} & 16.42{\scriptsize$\pm$0.06} & \textbf{16.32}{\scriptsize$\pm$0.03} & 64.25{\scriptsize$\pm$0.12} & 64.25{\scriptsize$\pm$0.20} \\
  & W4A3    & 11.94{\scriptsize$\pm$0.04} & \textbf{11.46}{\scriptsize$\pm$0.03} & 18.81{\scriptsize$\pm$0.01} & \textbf{18.05}{\scriptsize$\pm$0.06} & 59.82{\scriptsize$\pm$0.36} & \textbf{60.84}{\scriptsize$\pm$0.12} \\
  & W4A4KV4 & 10.39{\scriptsize$\pm$0.02} & \textbf{10.33}{\scriptsize$\pm$0.03} & 16.66{\scriptsize$\pm$0.05} & \textbf{16.49}{\scriptsize$\pm$0.04} & 63.54{\scriptsize$\pm$0.35} & \textbf{63.83}{\scriptsize$\pm$0.35} \\
\midrule
\multirow{2}{*}{Mistral-7B}
  & W4A4    & 5.52{\scriptsize$\pm$0.01} & \textbf{5.48}{\scriptsize$\pm$0.02} & 8.81{\scriptsize$\pm$0.03} & \textbf{8.75}{\scriptsize$\pm$0.02} & 66.38{\scriptsize$\pm$0.14} & \textbf{66.50}{\scriptsize$\pm$0.16} \\
  & W4A3    & 6.22{\scriptsize$\pm$0.09} & \textbf{6.14}{\scriptsize$\pm$0.10} & 9.69{\scriptsize$\pm$0.01} & \textbf{9.55}{\scriptsize$\pm$0.01} & 63.53{\scriptsize$\pm$0.17} & \textbf{64.48}{\scriptsize$\pm$0.19} \\
\midrule
\multirow{3}{*}{Qwen2.5-7B}
  & W4A4    & 7.32{\scriptsize$\pm$0.01} & \textbf{7.25}{\scriptsize$\pm$0.03} & 12.64{\scriptsize$\pm$0.01} & \textbf{12.55}{\scriptsize$\pm$0.01} & 64.63{\scriptsize$\pm$0.10} & \textbf{64.75}{\scriptsize$\pm$0.15} \\
  & W4A3    & 8.39{\scriptsize$\pm$0.01} & \textbf{8.18}{\scriptsize$\pm$0.02} & 14.29{\scriptsize$\pm$0.03} & \textbf{13.93}{\scriptsize$\pm$0.01} & 62.00{\scriptsize$\pm$0.21} & \textbf{62.09}{\scriptsize$\pm$0.66} \\
  & W4A4KV4 & 7.37{\scriptsize$\pm$0.01} & \textbf{7.31}{\scriptsize$\pm$0.04} & 12.70{\scriptsize$\pm$0.01} & \textbf{12.62}{\scriptsize$\pm$0.01} & 64.30{\scriptsize$\pm$0.42} & \textbf{64.37}{\scriptsize$\pm$0.23} \\
\midrule
\multirow{2}{*}{Qwen3-14B}
& W4A4 & 9.21{\scriptsize$\pm$0.05} & \textbf{9.13}{\scriptsize$\pm$0.02} & 14.79{\scriptsize$\pm$0.10} & \textbf{14.63}{\scriptsize$\pm$0.02} & 66.99{\scriptsize$\pm$0.21} & \textbf{67.19}{\scriptsize$\pm$0.02} \\
  & W4A3 & 10.38{\scriptsize$\pm$0.05} & \textbf{10.18}{\scriptsize$\pm$0.03} & 16.33{\scriptsize$\pm$0.04} & \textbf{16.02}{\scriptsize$\pm$0.02} & 64.46{\scriptsize$\pm$0.04} & \textbf{64.89}{\scriptsize$\pm$0.24} \\
\bottomrule
\end{tabular}
\end{table}

\subsection{Main results}
\label{sec:exp_main}

\cref{tab:main} compares QuaRot with the uniform grid ($\times$) and with the \ours{} codebook ($\checkmark$).
Everything else is the same, so each difference within a row comes from the codebook alone.
W4A4 and W4A3 denote 4-bit weights with 4-bit and 3-bit activations, respectively, and W4A4KV4 denotes W4A4 with the KV cache also quantized to 4 bits.

With \ours{}, perplexity is lower in every setting.
The gains are larger with 3-bit activations, where each of the $8$ levels covers a wider range of values:
on Qwen3-8B, the WikiText-2 perplexity drops by $0.08$ at W4A4 and by $0.48$ at W4A3.
The zero-shot accuracy is never lower, and improves by about one point at W4A3 on Qwen3-8B and Mistral-7B.

\subsection{Restricting the levels to the INT8 grid}
\label{sec:exp_int8}

\Cref{tab:int8} evaluates \ours{}-INT8, whose levels lie on the 8-bit grid (\cref{sec:swlm}).
We compare two ways to obtain such a codebook.
The first simply rounds the levels of \ours{} to the nearest grid points.
The second is the exact search of Appendix \ref{app:dp}, which selects the $L$ grid points with the smallest reconstruction error among all 256 points.

Restricting the levels to the 8-bit grid costs little.
At W4A3, the exact search reaches the same reconstruction error as the unconstrained \ours{}, and its perplexity is close.
At W4A4, it gives an even lower reconstruction error and perplexity than the unconstrained \ours{}.
This is likely because the Lloyd iterations of \ours{} can stop at a local minimizer, while the exact search finds the best codebook on the grid (see \cref{thm:lloyd}).
In both settings, the exact search is also better than rounding.
Thus, \ours{}-INT8 keeps almost all of the accuracy of \ours{}, and it can run with the 8-bit integer arithmetic of current hardware.

\begin{table}[t]
\centering
\caption{Codebooks on the 8-bit integer grid (Qwen3-8B). $\cE/\cE_{\mathrm{unif}}$ is averaged over layers.
Mean $\pm$ standard deviation over three seeds.}
\label{tab:int8}
\small
\begin{tabular}{llccc}
\toprule
Setting & Codebook & $\cE/\cE_{\mathrm{unif}}$ $\downarrow$ & WikiText-2 $\downarrow$ & C4 $\downarrow$ \\
\midrule
\multirow{4}{*}{W4A3} & Uniform grid (QuaRot)         & 1.000 & 11.94{\scriptsize$\pm$0.04} & 18.81{\scriptsize$\pm$0.01} \\
                      & \ours{} (unconstrained)       & \textbf{0.866} & \textbf{11.46}{\scriptsize$\pm$0.03} & \textbf{18.05}{\scriptsize$\pm$0.06} \\
                      & \ours{}-INT8 (rounded levels) & 0.867 & 11.54{\scriptsize$\pm$0.05} & 18.15{\scriptsize$\pm$0.08} \\
                      & \ours{}-INT8 (exact search)       & \textbf{0.866} & 11.51{\scriptsize$\pm$0.03} & 18.12{\scriptsize$\pm$0.02} \\
\midrule
\multirow{4}{*}{W4A4} & Uniform grid (QuaRot)         & 1.000 & 10.34{\scriptsize$\pm$0.04} & 16.42{\scriptsize$\pm$0.06} \\
                      & \ours{} (unconstrained)       & 0.841 & 10.26{\scriptsize$\pm$0.02} & 16.32{\scriptsize$\pm$0.03} \\
                      & \ours{}-INT8 (rounded levels) & 0.842 & 10.23{\scriptsize$\pm$0.04} & 16.28{\scriptsize$\pm$0.02} \\
                      & \ours{}-INT8 (exact search)       & \textbf{0.826} & \textbf{10.18}{\scriptsize$\pm$0.03} & \textbf{16.25}{\scriptsize$\pm$0.04} \\
\bottomrule
\end{tabular}
\end{table}

\subsection{Comparison with other importances}
\label{sec:exp_weighting}

\cref{tab:weighting} compares codebooks learned with different importances on Qwen3-8B W4A3.
As \cref{prop:decomp} predicts, $\alpha_{tj}=s_t^2$ gives the smallest reconstruction error $\cE$, on both calibration and held-out data.
The unweighted and Fisher codebooks also lower $\cE$, but their perplexity is worse than that of the uniform grid.
Only \ours{} improves perplexity over the uniform grid.

\begin{table}[t]
\centering
\caption{Effect of the importance in the Lloyd--Max objective (Qwen3-8B, W4A3). $\cE/\cE_{\mathrm{unif}}$ is the activation reconstruction error relative to the uniform grid, averaged over layers. Mean $\pm$ standard deviation over three seeds.}
\label{tab:weighting}
\small
\begin{tabular}{lcccc}
\toprule
Importance & $\cE/\cE_{\mathrm{unif}}$ (calib.) $\downarrow$ & $\cE/\cE_{\mathrm{unif}}$ (held-out) $\downarrow$ & WikiText-2 $\downarrow$ & C4 $\downarrow$ \\
\midrule
Uniform grid (QuaRot)  & 1.000 & 1.000 & 11.94{\scriptsize$\pm$0.04} & 18.81{\scriptsize$\pm$0.01} \\
Unweighted ($\alpha_{tj}=1$)   & 0.903{\scriptsize$\pm$0.004} & 0.904{\scriptsize$\pm$0.004} & 12.31{\scriptsize$\pm$0.04} & 18.92{\scriptsize$\pm$0.01} \\
$\alpha_{tj}=s_t^2$ (\ours{})  & \textbf{0.866}{\scriptsize$\pm$0.001} & \textbf{0.866}{\scriptsize$\pm$0.000} & \textbf{11.46}{\scriptsize$\pm$0.03} & \textbf{18.05}{\scriptsize$\pm$0.06} \\
Diagonal Fisher        & 0.872{\scriptsize$\pm$0.003} & 0.873{\scriptsize$\pm$0.002} & 12.28{\scriptsize$\pm$0.09} & 18.94{\scriptsize$\pm$0.07} \\
\bottomrule
\end{tabular}
\end{table}

\subsection{Analysis of the codebooks}
\label{sec:exp_analysis}

\begin{figure}[t]
    \centering
    \includegraphics[width=\linewidth]{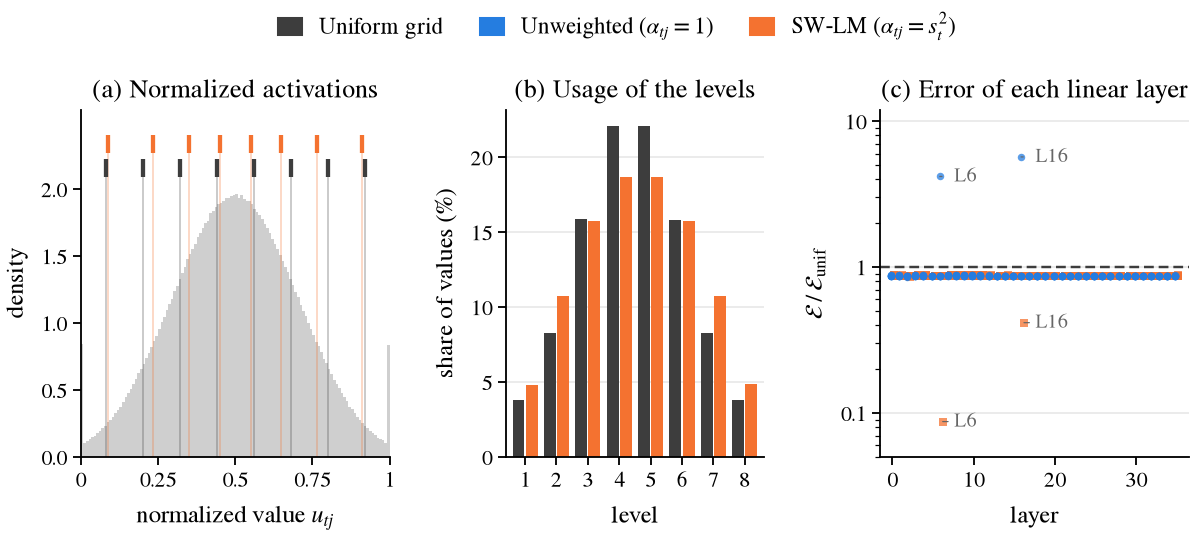}
    \caption{Codebooks on Qwen3-8B, W4A3. (a) Histogram of the normalized values $u_{tj}$, pooled over linear layers, with the levels of the uniform grid and \ours{}. The uniform levels are shown at their own clipping ratio. (b) Share of the values assigned to each level. (c) Reconstruction error of each linear layer relative to the uniform grid, averaged over three seeds.}
    \label{fig:analysis}
\end{figure}

\Cref{fig:analysis} shows how the learned codebooks differ from the uniform grid.
The normalized values are concentrated in the middle of $[0,1]$ (see \cref{fig:analysis}a).
With the uniform grid, each of the two middle levels receives $22\%$ of the values, while each of the two outer levels receives less than $4\%$ (see \cref{fig:analysis}b).
\ours{} moves its inner levels toward the middle, so the values are spread more evenly over the levels.

\Cref{fig:analysis}c shows the reconstruction error of each linear layer.
In most layers, the unweighted codebook and \ours{} reduce the error by a similar amount, about $13\%$.
The two codebooks differ sharply only in the down projections of layers 6 and 16.
The down projection is the last linear layer of the MLP block, which maps the intermediate features back to the hidden dimension.
In these two layers, a few tokens have scales more than $100$ times the median, and they cause most of the error.
The unweighted codebook fits its levels to the many small-scale tokens, so its error in these layers is much larger than that of the uniform grid.
In contrast, \ours{} gives large weights to the few large-scale tokens, and its error is far below that of the uniform grid.
This is consistent with \cref{tab:weighting}.
Averaged over layers, the unweighted codebook has a lower error than the uniform grid, because it is better in almost all layers.
However, in the two layers with the largest error, its error is four to five times that of the uniform grid, and its perplexity becomes worse.

\subsection{Distribution of the token scales}
\label{sec:exp_scales}

\begin{figure}[t]
    \centering
    \includegraphics[width=0.8\linewidth]{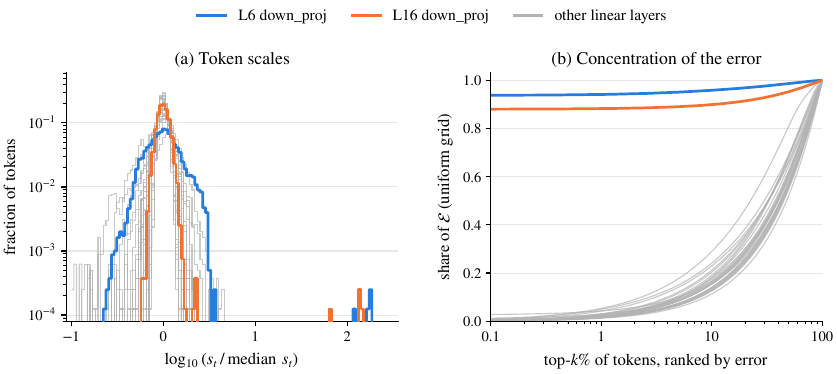}
    \caption{Token scales of the input activations of every linear layer in Qwen3-8B. (a) Histogram of the scales $s_t$ relative to their median. (b) Share of the reconstruction error $\cE$ of the uniform grid caused by the top-$k\%$ of tokens, ranked by their error.}
    \label{fig:token_scales}
\end{figure}

\Cref{fig:token_scales} shows how the token scales are distributed in each linear layer.
In most layers, the scales of almost all tokens are within a factor of three of the median (see \cref{fig:token_scales}a).
The error is spread over many tokens, and the top $10\%$ of tokens cause less than a third of $\cE$ (see \cref{fig:token_scales}b).
The down projections of layers 6 and 16 are different.
In these two layers, a few tokens have scales more than $100$ times the median, and the top $0.1\%$ of tokens cause about $90\%$ of $\cE$.
These are the tokens with massive activations \citep{sun2024massive}.
Since the error grows with $s_t^2$, the codebook of these layers should fit these few tokens well, and \ours{} does so through its importance $s_t^2$.

\section{Conclusion}
\label{sec:conclusion}

We proposed \ours{}, a Lloyd--Max codebook for low-bit activation quantization of LLMs.
We showed that, with importance $s_t^2$, the Lloyd--Max objective equals the activation reconstruction error.
On four LLMs, \ours{} lowered the perplexity of QuaRot in every setting and kept or improved its zero-shot accuracy, with the largest gains at 3-bit activations.
Its INT8 variant keeps almost the same accuracy and can use the 8-bit integer arithmetic of current hardware.
We also found that the importance $s_t^2$ is essential in a few layers where tokens with massive activations cause most of the error.

Our work has three limitations.
First, current GPUs do not support fast matrix multiplication with learned levels, so we report accuracy only and leave speed to future hardware and kernels; \ours{}-INT8 partly addresses this by using 8-bit integer arithmetic.
Second, \ours{} minimizes the error of the layer input, not of the layer output or the final loss.
Third, we evaluate models with up to 14B parameters, and larger models and other model families such as Llama are left for future work.
Future work also includes objectives that account for the weights.

\bibliography{main}

@article{frantar2022gptq,
  title={Gptq: Accurate post-training quantization for generative pre-trained transformers},
  author={Frantar, Elias and Ashkboos, Saleh and Hoefler, Torsten and Alistarh, Dan},
  journal={arXiv preprint arXiv:2210.17323},
  year={2022}
}

@inproceedings{xiao2023smoothquant,
  title={Smoothquant: Accurate and efficient post-training quantization for large language models},
  author={Xiao, Guangxuan and Lin, Ji and Seznec, Mickael and Wu, Hao and Demouth, Julien and Han, Song},
  booktitle={International conference on machine learning},
  pages={38087--38099},
  year={2023},
  organization={PMLR}
}

@article{dettmers2022gpt3,
  title={Gpt3. int8 (): 8-bit matrix multiplication for transformers at scale},
  author={Dettmers, Tim and Lewis, Mike and Belkada, Younes and Zettlemoyer, Luke},
  journal={Advances in neural information processing systems},
  volume={35},
  pages={30318--30332},
  year={2022}
}

@article{dettmers2023qlora,
  title={Qlora: Efficient finetuning of quantized llms},
  author={Dettmers, Tim and Pagnoni, Artidoro and Holtzman, Ari and Zettlemoyer, Luke},
  journal={Advances in neural information processing systems},
  volume={36},
  pages={10088--10115},
  year={2023}
}

@inproceedings{jacob2018quantization,
  title={Quantization and training of neural networks for efficient integer-arithmetic-only inference},
  author={Jacob, Benoit and Kligys, Skirmantas and Chen, Bo and Zhu, Menglong and Tang, Matthew and Howard, Andrew and Adam, Hartwig and Kalenichenko, Dmitry},
  booktitle={2018 IEEE/CVF conference on computer vision and pattern recognition},
  pages={2704--2713},
  year={2018},
  organization={IEEE}
}

@article{sun2024massive,
  title={Massive activations in large language models},
  author={Sun, Mingjie and Chen, Xinlei and Kolter, J Zico and Liu, Zhuang},
  journal={arXiv preprint arXiv:2402.17762},
  year={2024}
}

@article{ashkboos2024quarot,
  title={Quarot: Outlier-free 4-bit inference in rotated llms},
  author={Ashkboos, Saleh and Mohtashami, Amirkeivan and Croci, Maximilian L and Li, Bo and Cameron, Pashmina and Jaggi, Martin and Alistarh, Dan and Hoefler, Torsten and Hensman, James},
  journal={Advances in Neural Information Processing Systems},
  volume={37},
  pages={100213--100240},
  year={2024}
}

@article{chee2023quip,
  title={Quip: 2-bit quantization of large language models with guarantees},
  author={Chee, Jerry and Cai, Yaohui and Kuleshov, Volodymyr and De Sa, Christopher M},
  journal={Advances in neural information processing systems},
  volume={36},
  pages={4396--4429},
  year={2023}
}

@inproceedings{tseng2024quipsharp,
  title     = {{QuIP\#}: Even Better {LLM} Quantization with {H}adamard Incoherence and Lattice Codebooks},
  author    = {Tseng, Albert and Chee, Jerry and Sun, Qingyao and Kuleshov, Volodymyr and De Sa, Christopher},
  booktitle = {International Conference on Machine Learning},
  year      = {2024}
}

@inproceedings{liu2025spinquant,
  title={Spinquant: Llm quantization with learned rotations},
  author={Liu, Zechun and Zhao, Changsheng and Fedorov, Igor and Soran, Bilge and Choudhary, Dhruv and Krishnamoorthi, Raghuraman and Chandra, Vikas and Tian, Yuandong and Blankevoort, Tijmen},
  booktitle={International Conference on Learning Representations},
  volume={2025},
  pages={92009--92032},
  year={2025}
}

@article{kim2023squeezellm,
  title={Squeezellm: Dense-and-sparse quantization},
  author={Kim, Sehoon and Hooper, Coleman and Gholami, Amir and Dong, Zhen and Li, Xiuyu and Shen, Sheng and Mahoney, Michael W and Keutzer, Kurt},
  journal={arXiv preprint arXiv:2306.07629},
  year={2023}
}

@article{hooper2024kvquant,
  title={Kvquant: Towards 10 million context length llm inference with kv cache quantization},
  author={Hooper, Coleman and Kim, Sehoon and Mohammadzadeh, Hiva and Mahoney, Michael W and Shao, Yakun S and Keutzer, Kurt and Gholami, Amir},
  journal={Advances in Neural Information Processing Systems},
  volume={37},
  pages={1270--1303},
  year={2024}
}

@article{elhoushi2025any4,
  title={any4: Learned 4-bit numeric representation for llms},
  author={Elhoushi, Mostafa and Johnson, Jeff},
  journal={arXiv preprint arXiv:2507.04610},
  year={2025}
}

@article{elangovan2025bcq,
  title={LO-BCQ: Locally Optimal Block Clustered Quantization for 4-bit (W4A4) LLM Inference},
  author={Elangovan, Reena and Sakr, Charbel and Raghunathan, Anand and Khailany, Brucek},
  journal={Transactions on Machine Learning Research},
  year={2025}
}

@inproceedings{choi2025rcp,
  title     = {Rotate, Clip, and Partition: Towards {W2A4KV4} Quantization by Integrating Rotation and Learnable Non-uniform Quantizer},
  author    = {Choi, Euntae and Song, Sumin and Lim, Woosang and Yoo, Sungjoo},
  booktitle = {Findings of the Association for Computational Linguistics: EMNLP},
  year      = {2025}
}

@inproceedings{guo2024flute,
  title     = {Fast Matrix Multiplications for Lookup Table-Quantized {LLMs}},
  author    = {Guo, Han and Brandon, William and Cholakov, Radostin and Ragan-Kelley, Jonathan and Xing, Eric P. and Kim, Yoon},
  booktitle = {Findings of the Association for Computational Linguistics: EMNLP},
  year      = {2024}
}

@article{rouhani2023microscaling,
  title={Microscaling data formats for deep learning},
  author={Rouhani, Bita Darvish and Zhao, Ritchie and More, Ankit and Hall, Mathew and Khodamoradi, Alireza and Deng, Summer and Choudhary, Dhruv and Cornea, Marius and Dellinger, Eric and Denolf, Kristof and others},
  journal={arXiv preprint arXiv:2310.10537},
  year={2023}
}

@article{lloyd1982least,
  title={Least squares quantization in PCM},
  author={Lloyd, Stuart},
  journal={IEEE transactions on information theory},
  volume={28},
  number={2},
  pages={129--137},
  year={1982},
  publisher={IEEE}
}

@article{max1960quantizing,
  title={Quantizing for minimum distortion},
  author={Max, Joel},
  journal={IRE Transactions on Information Theory},
  volume={6},
  number={1},
  pages={7--12},
  year={1960},
  publisher={IEEE}
}

@article{gray1998quantization,
  title={Quantization},
  author={Gray, Robert M. and Neuhoff, David L.},
  journal={IEEE transactions on information theory},
  volume={44},
  number={6},
  pages={2325--2383},
  year={1998},
  publisher={IEEE}
}

@article{wang2011ckmeans,
  title   = {{Ckmeans.1d.dp}: Optimal $k$-means Clustering in One Dimension by Dynamic Programming},
  author  = {Wang, Haizhou and Song, Mingzhou},
  journal = {The R Journal},
  volume  = {3},
  number  = {2},
  pages   = {29--33},
  year    = {2011}
}

@article{su2024roformer,
  title   = {{RoFormer}: Enhanced Transformer with Rotary Position Embedding},
  author  = {Su, Jianlin and Ahmed, Murtadha and Lu, Yu and Pan, Shengfeng and Bo, Wen and Liu, Yunfeng},
  journal = {Neurocomputing},
  volume  = {568},
  year    = {2024}
}

@article{yang2025qwen3,
  title   = {Qwen3 Technical Report},
  author  = {Yang, An and others},
  journal = {arXiv preprint arXiv:2505.09388},
  year    = {2025}
}

@article{qwen2025qwen25,
  title   = {Qwen2.5 Technical Report},
  author  = {{Qwen Team}},
  journal = {arXiv preprint arXiv:2412.15115},
  year    = {2025}
}

@article{jiang2023mistral,
  title   = {Mistral {7B}},
  author  = {Jiang, Albert Q. and Sablayrolles, Alexandre and Mensch, Arthur and Bamford, Chris and Chaplot, Devendra Singh and de las Casas, Diego and Bressand, Florian and Lengyel, Gianna and Lample, Guillaume and Saulnier, Lucile and others},
  journal = {arXiv preprint arXiv:2310.06825},
  year    = {2023}
}

@article{merity2016pointer,
  title={Pointer sentinel mixture models},
  author={Merity, Stephen and Xiong, Caiming and Bradbury, James and Socher, Richard},
  journal={arXiv preprint arXiv:1609.07843},
  year={2016}
}

@article{raffel2020exploring,
  title={Exploring the limits of transfer learning with a unified text-to-text transformer},
  author={Raffel, Colin and Shazeer, Noam and Roberts, Adam and Lee, Katherine and Narang, Sharan and Matena, Michael and Zhou, Yanqi and Li, Wei and Liu, Peter J},
  journal={Journal of machine learning research},
  volume={21},
  number={140},
  pages={1--67},
  year={2020}
}

@misc{gao2024lmeval,
  title        = {A Framework for Few-shot Language Model Evaluation},
  author       = {Gao, Leo and Tow, Jonathan and Abbasi, Baber and Biderman, Stella and Black, Sid and DiPofi, Anthony and Foster, Charles and Golding, Laurence and Hsu, Jeffrey and Le Noac'h, Alain and others},
  year         = {2024},
  publisher    = {Zenodo},
  howpublished = {\url{https://github.com/EleutherAI/lm-evaluation-harness}}
}

@inproceedings{bisk2020piqa,
  title={Piqa: Reasoning about physical commonsense in natural language},
  author={Bisk, Yonatan and Zellers, Rowan and Gao, Jianfeng and Choi, Yejin and others},
  booktitle={Proceedings of the AAAI conference on artificial intelligence},
  volume={34},
  number={05},
  pages={7432--7439},
  year={2020}
}

@article{clark2018think,
  title={Think you have solved question answering? try arc, the ai2 reasoning challenge},
  author={Clark, Peter and Cowhey, Isaac and Etzioni, Oren and Khot, Tushar and Sabharwal, Ashish and Schoenick, Carissa and Tafjord, Oyvind},
  journal={arXiv preprint arXiv:1803.05457},
  year={2018}
}

@inproceedings{zellers2019hellaswag,
  title={Hellaswag: Can a machine really finish your sentence?},
  author={Zellers, Rowan and Holtzman, Ari and Bisk, Yonatan and Farhadi, Ali and Choi, Yejin},
  booktitle={Proceedings of the 57th annual meeting of the association for computational linguistics},
  pages={4791--4800},
  year={2019}
}

@article{sakaguchi2021winogrande,
  title={Winogrande: An adversarial winograd schema challenge at scale},
  author={Sakaguchi, Keisuke and Bras, Ronan Le and Bhagavatula, Chandra and Choi, Yejin},
  journal={Communications of the ACM},
  volume={64},
  number={9},
  pages={99--106},
  year={2021},
  publisher={ACM, New York, NY, USA}
}

@inproceedings{paperno2016lambada,
  title={The LAMBADA dataset: Word prediction requiring a broad discourse context},
  author={Paperno, Denis and Kruszewski, Germ{\'a}n and Lazaridou, Angeliki and Pham, Ngoc-Quan and Bernardi, Raffaella and Pezzelle, Sandro and Baroni, Marco and Boleda, Gemma and Fern{\'a}ndez, Raquel},
  booktitle={Proceedings of the 54th annual meeting of the association for computational linguistics (volume 1: Long papers)},
  pages={1525--1534},
  year={2016}
}

@inproceedings{clark2019boolq,
  title={Boolq: Exploring the surprising difficulty of natural yes/no questions},
  author={Clark, Christopher and Lee, Kenton and Chang, Ming-Wei and Kwiatkowski, Tom and Collins, Michael and Toutanova, Kristina},
  booktitle={Proceedings of the 2019 Conference of the North American Chapter of the Association for Computational Linguistics: Human Language Technologies, Volume 1 (Long and Short Papers)},
  pages={2924--2936},
  year={2019}
}

@inproceedings{mihaylov2018can,
  title={Can a suit of armor conduct electricity? a new dataset for open book question answering},
  author={Mihaylov, Todor and Clark, Peter and Khot, Tushar and Sabharwal, Ashish},
  booktitle={Proceedings of the 2018 conference on empirical methods in natural language processing},
  pages={2381--2391},
  year={2018}
}
\bibliographystyle{tmlr}

\newpage
\appendix

% ===========================================================================
\section{Proofs}
\label{app:proofs}
% ===========================================================================

\subsection{Proof of \cref{prop:decomp}}
\label{app:proof_decomp}
\begin{proof}
By \eqref{eq:normalize}, $x_{tj}=s_t\tilde u_{tj}+z_t$ for every entry, clipped or not.
Since $\cC\subset[0,1]$, the nearest level of $\tilde u_{tj}>1$ is $c_L$, which is also the nearest level of $\clip(\tilde u_{tj},0,1)=1$; similarly for $\tilde u_{tj}<0$.
Hence $Q_{\cC}(u_{tj})=Q_{\cC}(\tilde u_{tj})$ and
\[
x_{tj}-\hat x_{tj}=(s_t\tilde u_{tj}+z_t)-(s_tQ_{\cC}(\tilde u_{tj})+z_t)=s_t\bigl(\tilde u_{tj}-Q_{\cC}(\tilde u_{tj})\bigr).
\]
Squaring and summing over $t$ and $j$ gives $\cE(\cC)=J_\alpha(\cC)$ with $\alpha_{tj}=s_t^2$.
\end{proof}
\subsection{Proof of \cref{thm:lloyd}}
\label{app:proof_lloyd}

Throughout, we assume $r=1$ and $s_t>0$ for all $t$.
Then $\tilde u_{tj}=u_{tj}\in[0,1]$.
We write the normalized values as $u_1,\dots,u_N$ and their importances as $\alpha_1,\dots,\alpha_N$, where $\alpha_n=s_t^2>0$ if $u_n$ comes from token $t$.
If a value is equally close to two levels, it is assigned to the smaller one, so the nearest level is always uniquely defined.
For a codebook $\cC=\{c_1,\dots,c_L\}$ and an assignment $a:\{1,\dots,N\}\to\{1,\dots,L\}$, let
\[
  J(\cC,a)=\sum_{n=1}^N\alpha_n\bigl(u_n-c_{a(n)}\bigr)^2 .
\]
Then $J(\cC)=J(\cC,a_{\cC})$, where $a_{\cC}$ assigns every value to its nearest level in $\cC$.

\begin{lemma}[Assignment step]
\label{lem:nn}
For a fixed codebook $\cC$, $J(\cC,a)\ge J(\cC,a_{\cC})=J(\cC)$ for every assignment $a$.
\end{lemma}
\begin{proof}
Each term $\alpha_n(u_n-c_{a(n)})^2$ depends only on $a(n)$, and since $\alpha_n>0$, it is smallest when $c_{a(n)}$ is the level nearest to $u_n$.
\end{proof}

\begin{lemma}[Update step]
\label{lem:centroid}
Let $V\subseteq\{1,\dots,N\}$ be nonempty, $A=\sum_{n\in V}\alpha_n$, $f(c)=\sum_{n\in V}\alpha_n(u_n-c)^2$ and $\bar c=A^{-1}\sum_{n\in V}\alpha_nu_n$.
Then $f(c)=f(\bar c)+A(c-\bar c)^2$ for all $c\in\R$.
In particular, $\bar c$ is the unique minimizer of $f$, and $\bar c\in[0,1]$ if all $u_n\in[0,1]$.
\end{lemma}
\begin{proof}
Writing $u_n-c=(u_n-\bar c)+(\bar c-c)$,
\[
f(c)=\sum_{n\in V}\alpha_n(u_n-\bar c)^2+2(\bar c-c)\sum_{n\in V}\alpha_n(u_n-\bar c)+(\bar c-c)^2\sum_{n\in V}\alpha_n .
\]
The middle term is zero since $\sum_{n\in V}\alpha_n(u_n-\bar c)=0$, the first term is $f(\bar c)$, and the last term is $A(c-\bar c)^2$.
Finally, $\bar c$ is a weighted mean of values in $[0,1]$, so it lies in $[0,1]$.
\end{proof}

\begin{proof}[Proof of \cref{thm:lloyd}(a)]
Let $\cC^{(0)}=\cC_{\mathrm{unif}}$.
In the $i$-th iteration, the algorithm computes the assignment $a^{(i)}=a_{\cC^{(i-1)}}$ and then the codebook $\cC^{(i)}$ by moving every level with at least one assigned value to the weighted mean of its assigned values.
By \cref{lem:centroid}, all levels stay in $[0,1]$, so \cref{prop:decomp} applies to every $\cC^{(i)}$.

\emph{Monotonicity.}
By \cref{lem:nn}, \cref{lem:centroid} applied to each level, and the definition of $a^{(i)}$,
\[
J(\cC^{(i)})\le J(\cC^{(i)},a^{(i)})\le J(\cC^{(i-1)},a^{(i)})=J(\cC^{(i-1)}).
\]

\emph{Finite stopping.}
For an assignment $a$, let $S(a)$ be the sum, over all levels, of the weighted squared distances of the assigned values to their weighted mean.
By construction of $\cC^{(i)}$, $J(\cC^{(i)},a^{(i)})=S(a^{(i)})$, which depends only on $a^{(i)}$.
If some level changes at the $i$-th iteration, it is a level with assigned values, so by \cref{lem:centroid} the second inequality above is strict.
Hence $S(a^{(i)})<J(\cC^{(i-1)})\le S(a^{(i-1)})$ for $i\ge2$.
Thus the values $S(a^{(1)}),S(a^{(2)}),\dots$ strictly decrease as long as the levels change, so no assignment appears twice.
Since there are at most $L^N$ assignments, the levels stop changing after finitely many iterations, and the algorithm stops there if $I$ is large enough.

\emph{Conditions at stopping.}
When the levels stop changing at the $i$-th iteration, $\cC^{(i)}=\cC^{(i-1)}$.
Hence $a^{(i)}=a_{\cC^{(i)}}$, i.e., every value is assigned to its nearest level in the returned codebook, and every level with at least one assigned value is the weighted mean of its assigned values.

\emph{Comparison with the uniform grid.}
The returned codebook $\hat\cC$ is $\cC^{(i)}$ for some $i\ge0$, whether the algorithm stops because the levels stop changing or because it reaches $I$ iterations.
By monotonicity, $J(\hat\cC)\le J(\cC^{(0)})=J(\cC_{\mathrm{unif}})$.
Since both codebooks lie in $[0,1]$, \cref{prop:decomp} gives $\cE(\hat\cC)\le\cE(\cC_{\mathrm{unif}})$.
\end{proof}

\begin{proof}[Proof of \cref{thm:lloyd}(b)]
By \cref{prop:dp}, the search returns a codebook that minimizes $J$ over all codebooks of $L$ levels in $\cG$.
Since $\cG\subseteq[0,1]$, \cref{prop:decomp} gives $J=\cE$ on these codebooks, so the returned codebook also minimizes $\cE$ over them.
If $L-1$ divides $255$, then each uniform level satisfies
\[
\frac{k-1}{L-1}=\frac{(k-1)\cdot 255/(L-1)}{255}\in\cG,\qquad k=1,\dots,L,
\]
so $\cC_{\mathrm{unif}}$ is one of these codebooks.
Hence $\cE(\cC^{(\ell)}_{\mathrm{INT8}})\le\cE(\cC_{\mathrm{unif}})$.
For example, for $b=4$, $(k-1)/15=17(k-1)/255$.
\end{proof}

\subsection{Exact search for \ours{}-INT8}
\label{app:dp}
We describe how to solve \eqref{eq:obj} exactly when $\mathcal{D}=\cG$.
We assume $r=1$, so that $\tilde u_{tj}=u_{tj}\in[0,1]$, and as in \cref{app:proof_lloyd}, we write the $N$ normalized values as $u_1,\dots,u_N$.
The cost of a value $u$ from token $t$ assigned to a level $c$ is $s_t^2(u-c)^2$.
Let $g_1<\dots<g_M$ be the points of $\cG$ with $M=256$, i.e., $g_m=(m-1)/255$.
For $m'<m$, let $P(m',m)$ be the total cost of the values in $[g_{m'},g_m)$ when $g_{m'}$ and $g_m$ are consecutive levels, i.e., each such value is assigned to the nearer of the two, with ties assigned to $g_{m'}$.
Let $A(m)$ be the total cost of the values smaller than $g_m$ when all of them are assigned to $g_m$, and let $B(m)$ be the total cost of the values larger than or equal to $g_m$ when all of them are assigned to $g_m$.
Define $F(1,m)=A(m)$ and
\begin{equation}
  F(k,m) = \min_{m'<m}\bigl\{F(k-1,m') + P(m',m)\bigr\},\qquad k=2,\dots,L,
  \label{eq:dp}
\end{equation}
where $F(k,m)=\infty$ if $m<k$, since $k$ distinct levels cannot be placed at or below $g_m$.

\begin{proposition}
\label{prop:dp}
$\min_{\cC\subseteq\cG,\,|\cC|=L} J(\cC)=\min_{m}\{F(L,m)+B(m)\}$, and a minimizer is obtained by tracing back the minimizing $m'$ in \eqref{eq:dp}.
The total computational cost is $O(N\log N+LM^2)$.
\end{proposition}

\begin{proof}
Let $\cC=\{g_{m_1}<\dots<g_{m_L}\}\subseteq\cG$.
Since each value is assigned to its nearest level, the values smaller than $g_{m_1}$ are assigned to $g_{m_1}$, the values larger than or equal to $g_{m_L}$ are assigned to $g_{m_L}$, and the values in $[g_{m_k},g_{m_{k+1}})$ are split at the midpoint of the two levels.
Hence every value is counted exactly once in
\[
J(\cC)=A(m_1)+\sum_{k=1}^{L-1}P(m_k,m_{k+1})+B(m_L).
\]
By induction on $k$, $F(k,m)$ is the minimum of $A(m_1)+\sum_{i<k}P(m_i,m_{i+1})$ over all $m_1<\dots<m_k=m$.
Therefore $\min_m\{F(L,m)+B(m)\}$ is the minimum of $J$ over all codebooks of $L$ levels in $\cG$, and the minimizing levels are recovered by storing the minimizing $m'$ in \eqref{eq:dp}.

For the computational cost, we sort the values once, in $O(N\log N)$ time, and compute the cumulative sums of $s_t^2$, $s_t^2u$ and $s_t^2u^2$ over the sorted values.
For any range of the sorted values and any level $c$, the cost $\sum s_t^2(u-c)^2=\sum s_t^2u^2-2c\sum s_t^2u+c^2\sum s_t^2$ is then obtained in $O(1)$ time from these sums, once the end points of the range are known.
The end points of all ranges used above are grid points or midpoints of two grid points, which are multiples of $1/510$.
There are only $511$ such values, and their positions in the sorted values are found once by binary search in $O(M\log N)$ time.
Hence each of $A$, $B$ and $P$ is computed in $O(1)$ time, and \eqref{eq:dp} has $L$ stages with $O(M^2)$ pairs each, which gives $O(N\log N+LM^2)$ in total.
\end{proof}

For $L=16$ and $M=256$, \eqref{eq:dp} requires about $10^6$ operations per layer.
A similar exact method for one-dimensional $k$-means is given by \citet{wang2011ckmeans}.

\newpage

% ===========================================================================
\section{Details of the experiments}
\label{app:details}

\subsection{Models}
\label{app:models}
We use four publicly available decoder-only LLMs: Qwen3-8B, Qwen3-14B \citep{yang2025qwen3}, Mistral-7B \citep{jiang2023mistral} and Qwen2.5-7B \citep{qwen2025qwen25}.
All models are initialized from the checkpoints provided at \url{https://huggingface.co/Qwen/Qwen3-8B}, \url{https://huggingface.co/Qwen/Qwen3-14B}, \url{https://huggingface.co/mistralai/Mistral-7B-v0.1} and \url{https://huggingface.co/Qwen/Qwen2.5-7B}, respectively, and are loaded in BF16.
\Cref{tab:models} summarizes their architectures.
All four models use grouped-query attention, RoPE and a SwiGLU feed-forward module.
Qwen3-8B and Qwen3-14B additionally apply RMSNorm to the queries and keys before RoPE (QK-norm), and Qwen2.5-7B has biases in the query, key and value projections.
The large key bias of Qwen2.5-7B is the reason for the key centering of \cref{app:keycenter}.

\begin{table}[h]
\centering
\caption{\textbf{Architectures of the models.} $d$ and $d_{\mathrm{ff}}$ are the hidden and intermediate dimensions, and ``Hadamard order'' is the factorization of the online Hadamard matrices of size $d$ and $d_{\mathrm{ff}}$.}
\label{tab:models}
\small
\begin{tabular}{lcccccc}
\toprule
Model & \# layers & $d$ & $d_{\mathrm{ff}}$ & \# heads (Q / KV) & Head dim. & Hadamard order ($d$ / $d_{\mathrm{ff}}$) \\
\midrule
Qwen3-8B    & 36 & 4096 & 12288 & 32 / 8 & 128 & $2^{12}$ / $12 \cdot 2^{10}$ \\
Qwen3-14B   & 40 & 5120 & 17408 & 40 / 8 & 128 & $20 \cdot 2^{8}$ / $68 \cdot 2^{8}$ \\
Mistral-7B  & 32 & 4096 & 14336 & 32 / 8 & 128 & $2^{12}$ / $28 \cdot 2^{9}$ \\
Qwen2.5-7B  & 28 & 3584 & 18944 & 28 / 4 & 128 & $28 \cdot 2^{7}$ / $148 \cdot 2^{7}$ \\
\bottomrule
\end{tabular}
\end{table}

\subsection{Data description}
\label{app:data}

Table~\ref{tab:data} presents the descriptions of the datasets used in our experiments.
The calibration data are used to fit the activation codebooks, the clipping ratios and GPTQ, and the
remaining datasets are used only for evaluation.

\begin{table}[h]
\centering
\caption{\textbf{Descriptions of the datasets.} For the zero-shot tasks, ``Size'' is the number of
evaluation examples in the split used by lm-evaluation-harness.}
\label{tab:data}
\small
\begin{tabular}{llrll}
\toprule
Dataset & Split & Size & Usage & Metric \\
\midrule
WikiText-2 (\citealp{merity2016pointer})      & train      & $128 \times 2048$ tokens & Calibration & -- \\
\midrule
WikiText-2 (\citealp{merity2016pointer})      & test       & full split               & Language modeling & Perplexity \\
C4 (\citealp{raffel2020exploring})            & validation & $256 \times 2048$ tokens & Language modeling & Perplexity \\
\midrule
ARC-Challenge (\citealp{clark2018think})        & test       & 1,172  & Zero-shot & Accuracy \\
ARC-Easy (\citealp{clark2018think})             & test       & 2,376  & Zero-shot & Accuracy \\
BoolQ (\citealp{clark2019boolq})              & validation & 3,270  & Zero-shot & Accuracy \\
HellaSwag (\citealp{zellers2019hellaswag})    & validation & 10,042 & Zero-shot & Accuracy \\
LAMBADA (\citealp{paperno2016lambada})        & test       & 5,153  & Zero-shot & Accuracy \\
OpenBookQA (\citealp{mihaylov2018can})       & test       & 500    & Zero-shot & Accuracy \\
PIQA (\citealp{bisk2020piqa})                 & validation & 1,838  & Zero-shot & Accuracy \\
WinoGrande (\citealp{sakaguchi2021winogrande})& validation & 1,267  & Zero-shot & Accuracy \\
\bottomrule
\end{tabular}
\end{table}

\paragraph{Calibration data.} Following GPTQ and QuaRot, we concatenate all documents of the WikiText-2
training split (\texttt{wikitext-2-raw-v1}) with the separator \texttt{"\textbackslash n\textbackslash n"},
tokenize the result, and draw 128 windows of 2048 consecutive tokens at random starting positions.
The starting positions are determined by the calibration seed, so that each seed uses a different set
of calibration sequences.

\paragraph{Perplexity.} For WikiText-2, we concatenate the test split in the same way and split it
into non-overlapping windows of 2048 tokens. For C4, we follow the evaluation protocol of GPTQ:
we take the first 1,100 documents of the validation split, concatenate them, and keep the first
$256 \times 2048$ tokens. The perplexity is computed from the token-level cross-entropy averaged
over all predicted tokens.

\paragraph{Zero-shot tasks.} We use lm-evaluation-harness \citep{gao2024lmeval} without in-context examples.
For each task, we report the accuracy (\texttt{acc}), not the length-normalized accuracy (\texttt{acc\_norm}).
``Zero-shot'' in the main text is the simple average of the eight accuracies.

\subsection{Quantization settings}
\label{app:quant}

\paragraph{Simulation.}
All quantization is simulated in BF16.
We quantize all linear layers in the decoder blocks and keep the embeddings, output head, normalization layers and attention computation in BF16.

\paragraph{Rotation.}
We re-implement QuaRot \citep{ashkboos2024quarot} with randomized Hadamard matrices, whose random signs are fixed across seeds.

\paragraph{Weights.}
The weights are quantized to 4 bits per output channel by GPTQ \citep{frantar2022gptq} with act-order.

\paragraph{Activations.}
For both QuaRot and \ours{}, the clipping ratio $r$ of each layer is chosen from $\{1.00,0.98,\dots,0.22\}$ to minimize the reconstruction error on the calibration data.

\paragraph{KV cache.}
In the KV4 settings, the keys and values are quantized to 4 bits per token and per head.
For Qwen3-8B, the keys and values use \ours{} codebooks.
For Qwen2.5-7B, the keys use the key centering of \cref{app:keycenter}.

\subsection{Calibration procedure}
\label{app:swlm}

\paragraph{Sequential calibration.}
Following GPTQ, the model is calibrated layer by layer on the outputs of the already quantized preceding layers.
For each linear layer, we first fit the activation quantizer and then quantize the weights by GPTQ.

\paragraph{Fitting the codebooks.}
Each linear layer has its own codebook, fitted on 8,192 calibration tokens.
Starting from the uniform grid, we run 40 iterations of \cref{alg:swlm} on up to 4M randomly sampled values.
We then choose $r$ again with the new codebook, and repeat these two steps once more.
In the implementation, the update step uses the clipped values $u_{tj}$ instead of $\tilde u_{tj}$, which differs from $\cE$ only for the clipped values when $r<1$.
The unweighted codebook is fitted in the same way with $\alpha_{tj}=1$.

% \paragraph{Random seeds.}
% The seed determines the calibration data and the values sampled for the codebooks.
% The GPU computation of the codebooks is not exactly reproducible, and two runs with the same seed may differ by up to about $0.06$ in WikiText-2 perplexity.
% We therefore report the mean and standard deviation over seeds.

\subsection{Computational resources}
\label{app:compute}

All experiments were conducted on a single NVIDIA RTX PRO 6000 GPU with 96 GB VRAM per run; the peak GPU memory of a run is at most 27 GB.

% ===========================================================================

\newpage

\section{Additional results}
\label{app:more}

\subsection{Key centering for KV-cache quantization}
\label{app:keycenter}

Some models, such as Qwen2.5, add a large bias $b_k$ to the keys.
This bias widens the range of each key, so the per-token quantizer loses precision.
To avoid this, we subtract the mean of the keys before quantization and add it back afterwards.
Let $\kappa_t=W_kh_t+b_k$ be the key before RoPE, so that $k_t=\rope_t(\kappa_t)$ \citep{su2024roformer}, and let $\mu$ be the mean of $\kappa_t$ on the calibration data.
We quantize the keys as
\begin{equation}
  \hat k_t = \rope_t(\mu) + Q\bigl(k_t - \rope_t(\mu)\bigr).
  \label{eq:keycenter}
\end{equation}
The mean is taken before RoPE, because the bias is fixed before RoPE but rotates with the position after it.
The vector $\mu$ is stored once and needs no extra bits per token.
We apply key centering to both QuaRot and \ours{}, so it does not affect the comparison (\cref{tab:keycenter}).

\begin{table}[h]
\centering
\caption{Key centering on Qwen2.5-7B, W4A4KV4 (WikiText-2 perplexity).}
\label{tab:keycenter}
\small
\begin{tabular}{llc}
\toprule
Method & Key centering & Perplexity \\
\midrule
QuaRot  & $\times$     & 3326 \\
QuaRot  & $\checkmark$ & 7.37 \\
\ours{} & $\checkmark$ & \textbf{7.31} \\
\bottomrule
\end{tabular}
\end{table}

% ===========================================================================
% \section{Robustness to the calibration data}
% \label{app:robust}
% % ===========================================================================

% Since \ours{} emphasizes the large-scale tokens, which are few, one may worry that the codebook overfits the calibration data.
% \cref{tab:robust} reports the perplexity when the codebooks are calibrated on one dataset and evaluated on another, and for different numbers of calibration sequences.

% \begin{table}[h]
% \centering
% \caption{Robustness to the calibration data (Qwen3-8B, W4A3, WikiText-2 / C4 perplexity).}
% \label{tab:robust}
% \small
% \begin{tabular}{lccc}
% \toprule
% Calibration data & \# sequences & QuaRot & \ours{} \\
% \midrule
% \anote{default}        & \anote{default} & 11.93 / 18.86 & \textbf{11.46} / \textbf{18.10} \\
% WikiText-2             & \tbd{}          & \tbd{}        & \tbd{} \\
% C4                     & \tbd{}          & \tbd{}        & \tbd{} \\
% Code (e.g., The Stack) & \tbd{}          & \tbd{}        & \tbd{} \\
% \anote{default}        & 32              & \tbd{}        & \tbd{} \\
% \anote{default}        & 512             & \tbd{}        & \tbd{} \\
% \bottomrule
% \end{tabular}
% \end{table}

% ===========================================================================
\subsection{Combination with other rotations}
\label{app:spinquant}
% ===========================================================================
SpinQuant \citep{liu2025spinquant} learns the rotations to minimize the loss of the quantized model, instead of using random Hadamard rotations.
We re-implement it in our framework.
The rotations of the inputs of the query, key, value, gate and up projections (shared by all layers) and the per-head rotation of the input of the attention output projection are learned on the calibration data.
The weights are then quantized by GPTQ with act-order.
On top of the learned rotations, \ours{} replaces only the uniform activation grid.
\Cref{tab:spinquant} shows that \ours{} also improves SpinQuant at W4A3, and performs similarly at W4A4.
At W4A4, the WikiText-2 perplexity of SpinQuant is lower than that of the BF16 model.
This is because the rotations are learned on the WikiText-2 training split; without quantization, the learned rotations give the same perplexity as the BF16 model.

\begin{table}[h]
\centering
\caption{\ours{} on top of SpinQuant (our re-implementation) on Qwen3-8B. WikiText-2 / C4 perplexity. Each entry is the mean ($\pm$ standard deviation) over three seeds. The unquantized BF16 model gives 9.73 / 15.43.}
\label{tab:spinquant}
\small
\begin{tabular}{lcc}
\toprule
Setting & SpinQuant & SpinQuant + \ours{} \\
\midrule
W4A4 & \textbf{9.39}{\scriptsize$\pm$0.05} / 16.05{\scriptsize$\pm$0.05} & 9.41{\scriptsize$\pm$0.00} / \textbf{15.97}{\scriptsize$\pm$0.05} \\
W4A3 & 11.14{\scriptsize$\pm$0.09} / 18.68{\scriptsize$\pm$0.14} & \textbf{10.57}{\scriptsize$\pm$0.07} / \textbf{17.74}{\scriptsize$\pm$0.01} \\
\bottomrule
\end{tabular}
\end{table}

% ===========================================================================
\subsection{Computational cost}
\label{app:cost}
% ===========================================================================

\begin{table}[h]
\centering
\caption{Calibration time (seconds) of Qwen3-8B at W4A3 on one GPU. The times are approximate because the GPU was shared with other jobs.}
\label{tab:cost}
\small
\begin{tabular}{lccc}
\toprule
 & GPTQ & \ours{} & \ours{}-INT8 \\
\midrule
Time (s) & 118 & 222 & 111 \\
\bottomrule
\end{tabular}
\end{table}

Fitting the codebooks takes a few minutes, and the exact search of \ours{}-INT8 is faster than Lloyd.
This is a one-time cost per model.

% ===========================================================================

% ===========================================================================

\subsection{Per-task zero-shot accuracy}
\begin{table}[h]
\centering
\caption{Per-task zero-shot accuracy (\%) on Qwen3-8B, mean over three seeds. Both methods use act-order GPTQ. The better value in each pair is in bold.}
\label{tab:zeroshot}
\small
\resizebox{\linewidth}{!}{%
\begin{tabular}{llccccccccc}
\toprule
Setting & Method & PIQA & ARC-e & ARC-c & HellaSwag & WinoGrande & LAMBADA & BoolQ & OBQA & Avg. \\
\midrule
\multirow{2}{*}{W4A4} & QuaRot  & 75.34 & \textbf{81.52} & \textbf{53.70} & 55.03 & 67.11 & 63.32 & 86.08 & \textbf{31.87} & 64.25 \\
                      & \ours{} & \textbf{75.52} & 81.39 & 53.56 & \textbf{55.08} & \textbf{67.19} & \textbf{63.74} & \textbf{86.14} & 31.40 & 64.25 \\
\midrule
\multirow{2}{*}{W4A3} & QuaRot  & 72.69 & 75.97 & 44.57 & 50.85 & 64.04 & 58.13 & 82.91 & \textbf{29.40} & 59.82 \\
                      & \ours{} & \textbf{73.67} & \textbf{77.39} & \textbf{46.93} & \textbf{51.74} & \textbf{64.30} & \textbf{60.42} & \textbf{84.18} & 28.13 & \textbf{60.84} \\
\bottomrule
\end{tabular}}
\end{table}

\Cref{tab:zeroshot} shows the accuracy of each zero-shot task on Qwen3-8B.
Overall, \ours{} keeps or improves the accuracy of QuaRot.
At W4A4, the two methods are similar on every task, and at W4A3, \ours{} is better on seven of the eight tasks.

\subsection{Effect of the activation bit-width}
\label{sec:exp_bits}

\Cref{tab:bits} shows the WikiText-2 perplexity of QuaRot and \ours{} for 3, 4 and 6-bit activations with 4-bit weights.
The gain of \ours{} is largest at 3 bits and becomes smaller as the bit-width grows.
At 6 bits, the two methods perform similarly.
With more levels, the uniform grid is already fine enough, so the choice of the levels matters less.

\begin{table}[h]
\centering
\caption{WikiText-2 perplexity for different activation bit-widths (W4A$b$). Mean $\pm$ standard deviation over three calibration seeds; both methods use the same rotation and act-order GPTQ.}
\label{tab:bits}
\small
\begin{tabular}{llccc}
\toprule
Model & Method & A3 & A4 & A6 \\
\midrule
\multirow{2}{*}{Qwen3-8B}   & QuaRot  & 11.94{\scriptsize$\pm$0.04} & 10.34{\scriptsize$\pm$0.04} & \textbf{9.89}{\scriptsize$\pm$0.03} \\
                            & \ours{} & \textbf{11.46}{\scriptsize$\pm$0.03} & \textbf{10.26}{\scriptsize$\pm$0.02} & 9.91{\scriptsize$\pm$0.05} \\
\midrule
\multirow{2}{*}{Mistral-7B} & QuaRot  & 6.22{\scriptsize$\pm$0.09} & 5.52{\scriptsize$\pm$0.01} & 5.35{\scriptsize$\pm$0.02} \\
                            & \ours{} & \textbf{6.14}{\scriptsize$\pm$0.10} & \textbf{5.48}{\scriptsize$\pm$0.02} & \textbf{5.34}{\scriptsize$\pm$0.02} \\
\midrule
\multirow{2}{*}{Qwen2.5-7B} & QuaRot  & 8.39{\scriptsize$\pm$0.01} & 7.32{\scriptsize$\pm$0.01} & 7.00{\scriptsize$\pm$0.02} \\
                            & \ours{} & \textbf{8.18}{\scriptsize$\pm$0.02} & \textbf{7.25}{\scriptsize$\pm$0.03} & 7.00{\scriptsize$\pm$0.01} \\
\bottomrule
\end{tabular}
\end{table}

\end{document}